\documentclass[letterpaper,twocolumn,10pt]{article}
\usepackage{style/usenix2019_v3}

\usepackage{tikz}
\usepackage{amsmath}
\usepackage{booktabs}
\usepackage{xspace}

\begin{document}

\date{}

\newcommand{\sys}{DAM\xspace}
\newcommand{\resultpending}{\textit{[result pending]}}
\newcommand{\valuepending}{\textit{[value pending]}}

\title{\Large \bf \sys: Accelerating Out-of-Core GNN Training by Co-Optimizing Feature Access Shaping and NVMe Command Formation}

\author{
{\rm Gongqingjian Jiang, Zhiquan Lai, Menghan Jia, Lizhi Zhang,}\\
{\rm Liyang Wu, Kaiyuan Tian, Dongsheng Li\thanks{Dongsheng Li is the corresponding author}}\\
PDL Lab,\\
College of Computer Science and Technology, National University Of Defense Technology\\
Changsha, China \\
\{jianghydro, zqlai, jiamenghan12, zhanglizhi15, wuly58, kyt, dsli\}@nudt.edu.cn}

\maketitle

\begin{abstract}

\noindent Offloading node feature tables to solid-state drives (SSDs) enables billion-scale out-of-core (OOC) graph neural network (GNN) training on a single server, but sparse per-row SSD reads remain a primary bottleneck.
Existing OOC systems use multiple SSDs to increase aggregate read bandwidth.
Coalescing adjacent reads via greedy merging can raise utilization without adding SSDs, yet faces two barriers: (i) random feature placement and neighbor sampling leave few contiguous reads per mini-batch, and (ii) larger NVMe reads can lose throughput under unfavorable request sizes or misaligned boundaries.

We present \sys, an OOC GNN system that co-optimizes NVMe command formation and feature access shaping using a measured SSD bandwidth profile.
First, to avoid suboptimal merges, a device-aware read policy partitions contiguous SSD reads into high-throughput NVMe read commands.
Second, to expose profitable multi-row reads, \sys applies this policy to offline feature placement and online window-wise sampling across an accumulator window.
Finally, a pipelined execution engine overlaps GPU--SSD and CPU--GPU feature transfers with training.
Compared with the strongest baseline, \sys increases SSD read bandwidth by 22.4--152.7\%, reduces epoch time by 26.5--73.8\%, and preserves model accuracy.

\end{abstract}

\section{Introduction}
\label{sec:introduction}

Graph neural networks (GNNs)~\cite{scarselli2009gnn} are used in web-scale
recommendation~\cite{ying2018graph}, personalized notifications~\cite{linkedin2025notification},
and molecular property prediction~\cite{gilmer2017message}.
For single-server training on billion-scale graphs, the node feature
table~\cite{liuDiskGNNBridgingEfficiency2024} can exceed the available host
memory (e.g., 1.10~TB for IGB-full~\cite{khatuaIGBAddressingGaps2023},
Table~\ref{tab:graph_dataset_statistics}).
Out-of-core (OOC) training~\cite{parkGinexSSDenabledBillionscale2022} stores part
of the feature table on solid-state drives (SSDs) and fetches the rows needed
by each mini-batch~\cite{NIPS2017_5dd9db5e},
avoiding the hardware cost of provisioning multiple servers for distributed
training~\cite{zhengDistDGLDistributedGraph2021,gandhi2021p3,shiMomentCooptimizingPhysical2025}.
These feature reads are sparse and irregular, making feature gathers a training
bottleneck~\cite{shengOUTREOUTofCoreDeREdundancy2024,10.1145/3828523.3857094}.

\begin{figure}[t]
  \centering
  \includegraphics[width=\linewidth]{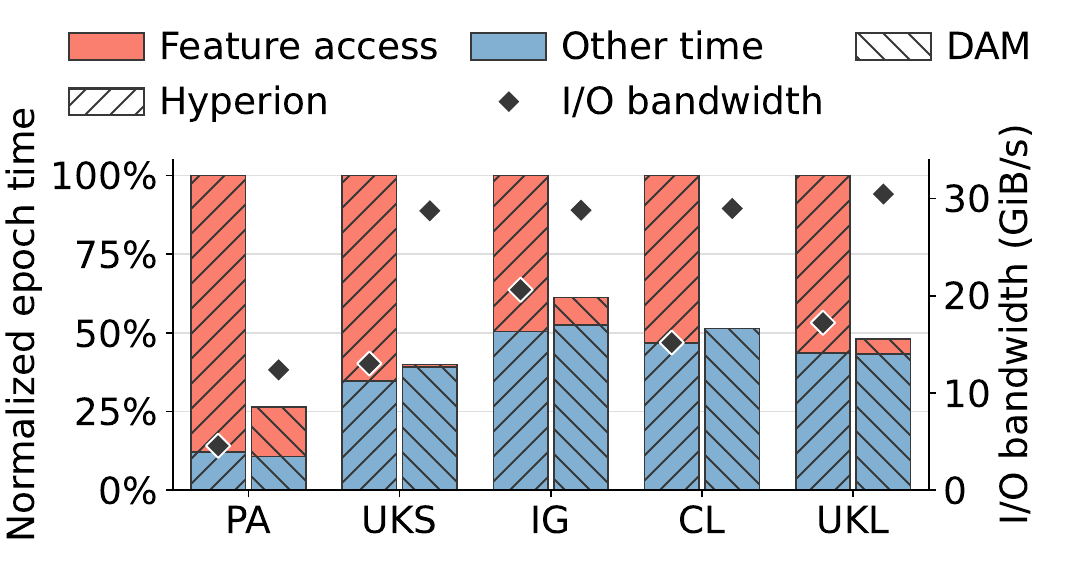}
  \caption{Epoch time breakdown (bars) normalized to Hyperion
    on five dataset, and I/O bandwidth (dots). Red marks the time spent waiting for feature access on the training critical path.}
  \label{fig:introduction_critical_path}
\end{figure}

OOC systems such as GIDS~\cite{parkAcceleratingSamplingAggregation2024} and
Hyperion~\cite{sun2025hyperion} submit NVMe read commands~\cite{nvmeNvm12}
directly from the graphics processing unit (GPU),
bypassing per-request processing by the host operating system, and read from
multiple SSDs in parallel to scale aggregate bandwidth.
However, even with four SSDs, Hyperion spends 87.9\% of its mean epoch time
waiting for features on Papers100M~\cite{huOpenGraphBenchmark2020}
(Figure~\ref{fig:introduction_critical_path}).
This stall arises because small per-row reads underutilize each drive: on a
single SSD, 512~B and 1~KiB random reads achieve roughly one eighth and one
quarter of 4~KiB bandwidth (Figure~\ref{fig:motivation_ssd_bandwidth}(b)).
Four 2~TB SSDs can already hold the largest feature table in our evaluation, so
provisioning extra SSDs solely for bandwidth is costly.
A natural alternative on the same hardware is to coalesce adjacent feature
requests into larger commands, following how host block
layers~\cite{linux-blk-mq} combine requests for adjacent sectors and graph
systems such as FlashGraph~\cite{zheng2015flashgraph} merge reads of the same
or adjacent pages.

Applying greedy merging directly to OOC GNN training, however, fails on two
fronts (Section~\ref{sec:greedy_merging_challenges}). First, batch-local merging
covers few SSD read bytes because random feature placement and random neighbor
sampling~\cite{NIPS2017_5dd9db5e} scatter misses across
SSDs and mini-batch boundaries; even widening
only the feature gather across mini-batches while holding placement and
sampling fixed leaves most reads unmerged
(Figure~\ref{fig:motivation_merge_opportunities}).
Second, on the GPU-direct path, given the same read addresses and bytes,
coalescing requests into larger NVMe read commands can still lower bandwidth.
The benefit depends on both request size and starting logical block address
(LBA)~\cite{nvmeNvm12}, as shown by the command-partition comparisons in
Figure~\ref{fig:motivation_merge_bandwidth}.
To decide which feature rows are worth storing adjacently and requesting
together, feature placement and neighbor sampling must therefore rely on how
the reader partitions contiguous misses into commands and estimates how much
read time those partitions save.

To link these decisions, we present \sys, an OOC GNN system that co-optimizes
NVMe command formation and feature access shaping around a shared device-aware
read policy. Because the GPU reader learns the actual missing addresses only
after cache lookup on the critical path, \sys precomputes this policy once
before training rather than comparing candidate partitions at run time. Derived
from a measured SSD bandwidth profile, feature row width, and address alignment
constraints, it identifies which command lengths outperform splitting and how
much read time each saves. Once the actual misses are known, the GPU reader uses
this precomputed policy for low-cost command formation
(Section~\ref{sec:nvme_command_formation}). Before misses are known, the same
cost criterion guides feature access shaping through offline feature
placement, an accumulator window that shares gathers across mini-batches, and
online window-wise sampling (Section~\ref{sec:feature_access_shaping}).

We implement \sys on Hyperion with a pipelined execution engine that serves SSD
reads and CPU feature cache transfers in parallel while overlapping feature
preparation with training on another window
(Section~\ref{sec:design_implementation}).
On Papers100M, \sys raises total feature I/O bandwidth from 4.56 to
12.37~GiB/s and cuts trainer wait from 13.82 to 2.46~s
(Figure~\ref{fig:introduction_critical_path}).
Across five datasets and three GNN models, \sys reduces epoch time by 26.5\%
to 73.8\% relative to the fastest competing baseline per workload
(Figure~\ref{fig:evaluation_epoch_time}, Section~\ref{sec:evaluation}), while
achieving test accuracy comparable to Hyperion on Papers100M and IGB-full
(Table~\ref{tab:final_accuracy}).

\begin{itemize}
  \item We identify why greedy merging fails in GPU-direct OOC GNN training,
        combining training requests and fixed-address experiments to separate
        scarce adjacent misses from command-partition and starting-LBA
        penalties.
  \item We develop a low-overhead method for the GPU to choose NVMe command
        partitions once cache lookup reveals the actual missing feature rows.
  \item We use the same read-cost criterion to guide which feature rows enter a
        feature gather together, before cache lookup determines which rows will
        reach the SSDs.
  \item We implement \sys on Hyperion with a pipelined execution engine and
        evaluate it across five datasets and three GNN models, showing large
        feature I/O bandwidth gains, reduced trainer wait, and shorter epoch
        times without hurting model accuracy.
\end{itemize}

\section{Background and Motivation}
\label{sec:background}
\subsection{Background}

\begin{figure}[t]
  \centering
  \includegraphics[width=\linewidth]{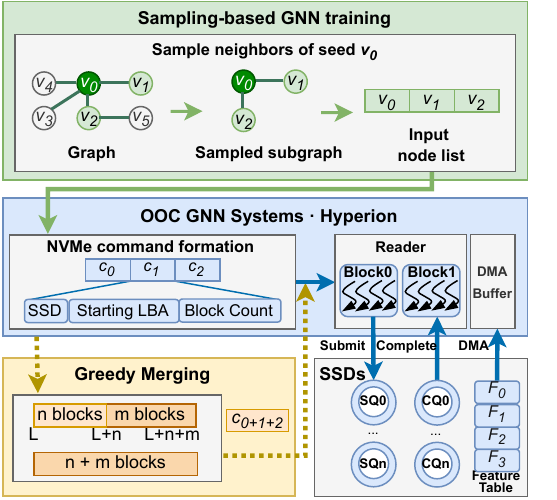}
  \caption{Neighbor sampling in sampling-based GNN training, NVMe command formation and direct feature reads in Hyperion and greedy merging of adjacent NVMe read commands.}
  \label{fig:background_sampler_hyperion_merge}
\end{figure}

\subsubsection{Sampling-based GNN Training}

A GNN learns node representations from graph structure and node features~\cite{scarselli2009gnn}.
Given a graph \(G=(V,E)\) with node set \(V\) and edge set \(E\), row \(v\) of
the node feature table \(X\) stores the input feature vector \(x_v\) for node
\(v\)~\cite{liuDiskGNNBridgingEfficiency2024}.
In sampling-based mini-batch training~\cite{NIPS2017_5dd9db5e}, the sampler starts
from a batch of labeled seed nodes and builds a computation
graph~\cite{gandhi2021p3} one hop per GNN layer
outward~\cite{gongGSamplerGeneralEfficient2023}. At each hop, it performs random neighbor sampling by drawing neighbors
uniformly without replacement from the adjacency list of each source node up to
the fanout for that layer, keeping all neighbors
when the list fits within the limit~\cite{dglNeighborSampler}.
Figure~\ref{fig:background_sampler_hyperion_merge} illustrates one hop around
seed node \(v_0\) with neighbors \(v_1,v_2,v_3,v_4\). With a fanout of two, the
draw shown selects \(v_1,v_2\), producing the sampled subgraph (computation
graph) and the input node list \([v_0,v_1,v_2]\). Another valid draw could
select \(v_2,v_4\) and yield \([v_0,v_2,v_4]\); across multiple layers this
expansion repeats hop by hop, so the required feature rows are unknown before
sampling.

Given the input node list, the system gathers the indexed feature rows from
\(X\) in the order required by the computation graph of that mini-batch as its
first-layer input~\cite{gandhi2021p3,liuDiskGNNBridgingEfficiency2024}. Each GNN layer updates node representations by aggregating
representations from sampled neighbors along the edges of this computation
graph; after \(L\) layers, the trainer computes the loss on the seed nodes and
updates model parameters by backpropagation~\cite{NIPS2017_5dd9db5e}.
In \sys, each mini-batch retains its own computation graph and parameter
update even when feature rows are fetched together
(Section~\ref{sec:windowed_feature_io}).

\subsubsection{Out-of-core GNN Systems}

When the node feature table outgrows host memory, out-of-core (OOC) training
stores feature rows on SSDs and fetches the rows indexed by each input node
list~\cite{liuDiskGNNBridgingEfficiency2024}.
GINEX~\cite{parkGinexSSDenabledBillionscale2022} caches feature rows in host memory and uses
\texttt{pread}~\cite{linuxPread} for SSD reads. OUTRE~\cite{shengOUTREOUTofCoreDeREdundancy2024}
reuses historical embeddings to reduce feature access. On host-mediated
paths, the host handles SSD requests, and SSD data pass through host memory
before reaching GPU memory. The extra movement and per-request processing can
bottleneck fine-grained feature gathers~\cite{sun2025hyperion,jiangGNNDriveReducingMemory2024}.

To see which rows reach the SSDs and how read commands are formed, we trace the
same input node list \([v_0,v_1,v_2]\) through Hyperion. Its GPU-direct
reader uses the BaM~\cite{qureshiGPUInitiatedOnDemandHighThroughput2023} driver
interface and manages NVMe queues in its own GPU kernels~\cite{sun2025hyperion}.
The GPU first checks each requested index against the feature caches in GPU
memory and host memory (omitted in
Figure~\ref{fig:background_sampler_hyperion_merge}), so only cache misses
proceed to SSDs. Suppose all three rows miss. Because general feature
placement need not map consecutive node IDs to contiguous addresses on one
drive, the GPU translates each missed node ID into a target SSD and a
device-local starting LBA. In Figure~\ref{fig:background_sampler_hyperion_merge},
the three misses happen to reside consecutively as rows \(F_0,F_1,F_2\) on one
SSD, yet Hyperion submits three separate fixed-size NVMe read commands
\(c_0,c_1,c_2\), each reading one feature row into the GPU DMA buffer. GPU
service warps place the commands in NVMe submission queues
(\texttt{SQ0}--\texttt{SQn}) and notify the controller. The SSDs transfer the
rows over PCIe into the buffer and post entries to NVMe completion queues
(\texttt{CQ0}--\texttt{CQn})~\cite{nvmeBase23}.

\subsection{Motivation}
\label{sec:motivation}

\begin{figure}[t]
  \centering
  \includegraphics[width=\linewidth]{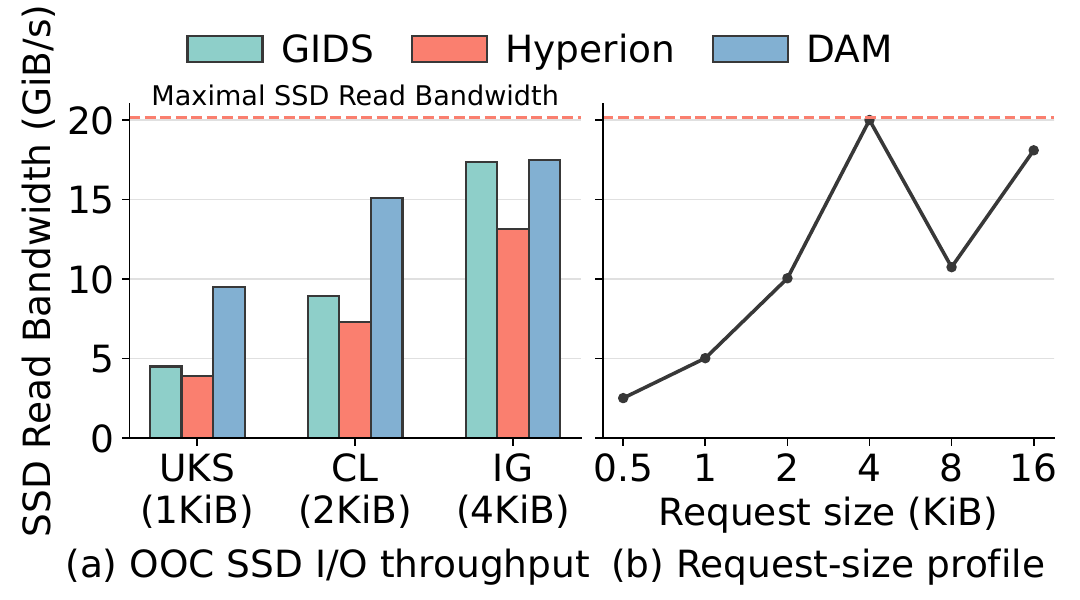}
  \caption{(a) SSD read bandwidth during GraphSAGE training.
    (b) SSD bandwidth profile for random reads under different request sizes.}
  \label{fig:motivation_ssd_bandwidth}
\end{figure}

To see what SSD read bandwidth per-row NVMe read commands actually sustain
during training, Figure~\ref{fig:motivation_ssd_bandwidth}(a) evaluates
four-SSD GraphSAGE~\cite{NIPS2017_5dd9db5e} training with GPU and host feature
caches disabled, so every requested feature row must be served from SSD. Bandwidth is measured over
epochs~2 and~3 as completed SSD read bytes divided by cumulative feature
service time, and compared against the 20.15~GiB/s reference bandwidth. On the
two small-row datasets, UKS (1~KiB rows) and ClueWeb12~\cite{lawClueWeb12}
(2~KiB rows), Hyperion
and GIDS (which sets its page size equal to the row width) reach only
19.3\%--44.4\% of this reference bandwidth.

Since four SSDs already meet the capacity requirement
(Section~\ref{sec:introduction}), we examine whether enlarging the request size
can deliver higher bandwidth on the same four drives.
Figure~\ref{fig:motivation_ssd_bandwidth}(b) reports the SSD bandwidth profile
for random reads measured on a single SSD and scaled by four. Moving from 1~KiB
to 4~KiB raises single-SSD bandwidth nearly fourfold, from 1.258 to 4.998~GiB/s,
corresponding to an increase from 5.03 to 19.99~GiB/s when scaled to four
drives. Because feature row width is fixed by each dataset, improving read
bandwidth on the same hardware without reading unrequested data requires
coalescing adjacent feature requests into larger NVMe read commands.

Existing host storage and graph systems achieve higher throughput through
request coalescing: both the Linux multi-queue block layer and
FlashGraph follow the shared principle of merging
adjacent requests into larger transfers so the storage stack issues fewer,
larger reads for the same requested data~\cite{linux-blk-mq,zheng2015flashgraph}. Applying this principle to GPU-direct
feature reads gives the \emph{greedy merging} baseline examined in this work.
Because Hyperion already maps each missing feature row to an SSD and a
512~B-aligned starting LBA, our GPU reader sorts missing rows within a single
feature gather by SSD and starting LBA, extends the current NVMe read command
while the next missing row is contiguous on the same SSD within a command
length limit, and starts a new command at any LBA gap, SSD change, or length
limit. In Figure~\ref{fig:background_sampler_hyperion_merge}, commands
\(c_0,c_1,c_2\) target consecutive blocks on one SSD for rows \(F_0,F_1,F_2\)
within that limit, so greedy merging replaces them with a single command
\(c_{0+1+2}\) that reads the exact same feature rows and bytes.

\section{Challenges of Greedy Merging}
\label{sec:greedy_merging_challenges}

Turning the merge in Figure~\ref{fig:background_sampler_hyperion_merge}
(Section~\ref{sec:motivation}) into an OOC training speedup rests on two
assumptions, which we test through two questions. During real training, what
share of SSD read bytes does the reader actually cover with multi-row NVMe read
commands? Once contiguous feature rows arrive together, does issuing fewer
commands read the exact same bytes faster?

\subsection{Batch-Local Merging Covers Few SSD Read Bytes}
\label{sec:challenge_opportunities}

\begin{figure}[t]
  \centering
  \includegraphics[width=\linewidth]{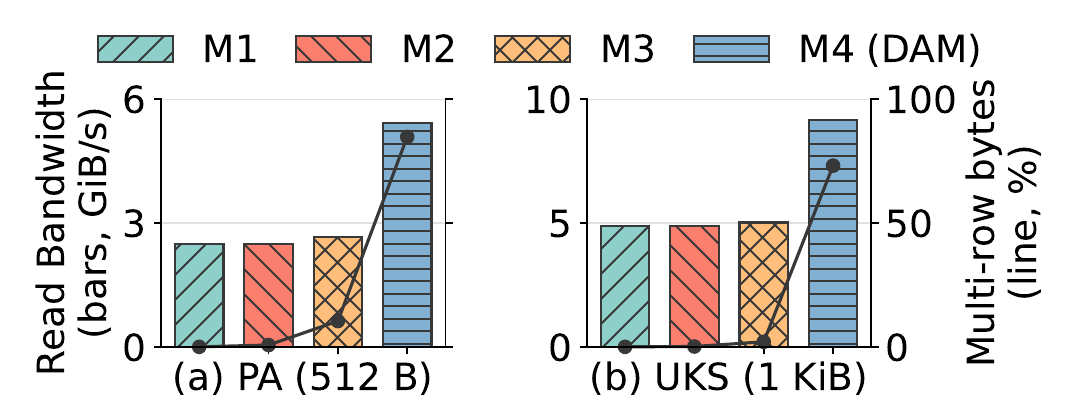}
  \caption{SSD read bandwidth (bars) and the share of completed SSD read bytes covered by multi-row NVMe read commands (lines) on Papers100M (a) and UKS (b).}
  \label{fig:motivation_merge_opportunities}
\end{figure}

During OOC GraphSAGE training, batch-local merging covers almost none of the
SSD read bytes and leaves SSD read bandwidth virtually unchanged. Comparing
single-row reads (\texttt{M1}) with batch-local merging (\texttt{M2}) while
holding the multi-row read policy fixed across \texttt{M2}--\texttt{M4},
Figure~\ref{fig:motivation_merge_opportunities} shows that multi-row NVMe read
commands cover only 0.73\% of completed SSD read bytes on Papers100M (512~B
feature rows) and 0.13\% on UKS (1~KiB rows), barely moving bandwidth from
\texttt{M1}. Two missing feature rows can share a command only if they occupy
contiguous LBAs on the same SSD and enter the same feature gather.
FlashGraph similarly brings nearby requests together by storing edge lists in
vertex order and scheduling active vertices in that order~\cite{zheng2015flashgraph}.
In \texttt{M2}, random feature
placement scatters graph-related rows across SSDs and LBAs, while random
neighbor sampling picks neighbors per mini-batch without regard to storage
address. This raises a natural question: are physically adjacent misses
simply separated by mini-batch boundaries?

Widening the feature gather across mini-batches still leaves most SSD read
bytes unmerged. To test how many physically adjacent misses are separated only
by mini-batch boundaries, \texttt{M3} widens only the gather scope, pooling
requests from 16 consecutive mini-batches into one shared feature gather while
keeping random feature placement, random neighbor sampling, per-mini-batch
parameter updates, and the read policy unchanged. Even across 16
mini-batches, multi-row commands cover only 10.40\% of completed SSD read
bytes on Papers100M and 2.02\% on UKS
(Figure~\ref{fig:motivation_merge_opportunities}). Passive pooling recovers some
cross-batch matches, yet remains limited because the physical locations of
feature rows and the sampled neighbors for each source are already fixed when
requests are gathered.

\textbf{Co-arriving missing rows.}
The read cost of a feature row depends on which other missing rows arrive in
the same feature gather: feature placement determines which rows are physically
adjacent, whereas gather scope and neighbor sampling determine which rows can
arrive together.
Under the same 16-mini-batch accumulator window and read policy, jointly
adapting feature placement and neighbor sampling (\texttt{M4}, \sys;
Section~\ref{sec:feature_access_shaping}) validates this insight: multi-row byte
coverage rises to 84.81\% on Papers100M (5.42~GiB/s) and 73.20\% on UKS
(9.17~GiB/s) in Figure~\ref{fig:motivation_merge_opportunities}, while
Section~\ref{sec:evaluation_ablation} isolates the individual contribution of
each factor.

\subsection{Fewer NVMe Read Commands Do Not Guarantee Higher Bandwidth}
\label{sec:challenge_partition}

\begin{figure}[t]
  \centering
  \includegraphics[width=\linewidth]{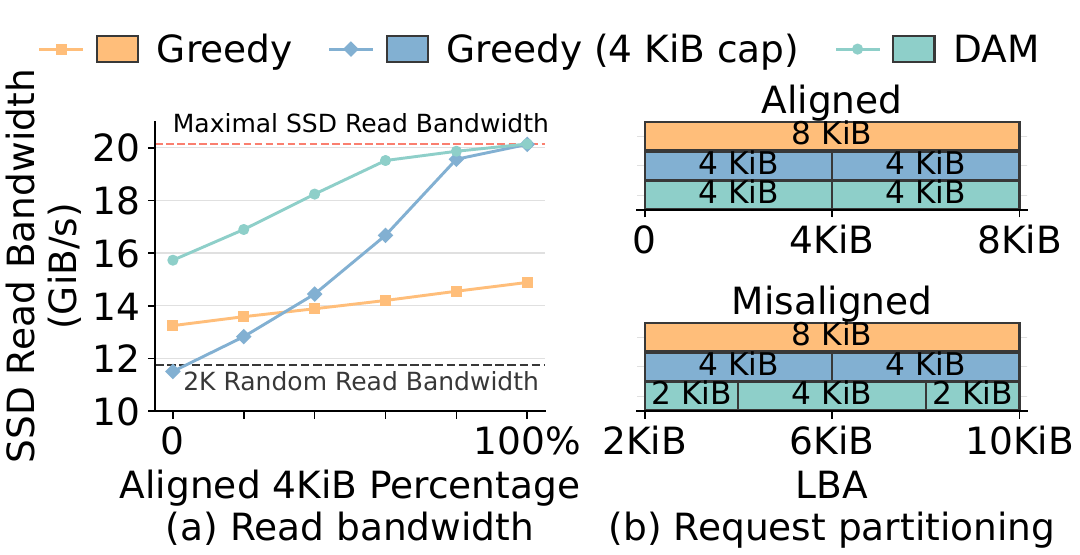}
  \caption{(a) SSD read bandwidth by merge policy and 4~KiB alignment ratio,
    the percentage of adjacent 2~KiB request pairs whose starting LBA falls
    on a 4~KiB boundary.
    (b) Command partitions for 8~KiB contiguous segments starting on a 4~KiB
    boundary (aligned) or 2~KiB past one (misaligned).}
  \label{fig:motivation_merge_bandwidth}
\end{figure}

Whereas Figure~\ref{fig:motivation_merge_opportunities} fixes the read policy
to examine which missing rows arrive together,
Figure~\ref{fig:motivation_merge_bandwidth} fixes the requested addresses and
bytes at each starting LBA alignment ratio and varies only the command
partition. Because GPU-direct reads bypass the host block layer and its
per-request software overhead (Section~\ref{sec:background}), whether issuing
fewer NVMe read commands improves throughput must be re-tested on this path.
Our measurements show that issuing fewer commands for the exact same contiguous
bytes can actually lower SSD read bandwidth. Across four SSDs, each contiguous
segment consists of four consecutive 2~KiB feature rows (8~KiB total). When
starting on a 4~KiB boundary, two 4~KiB commands (\texttt{Greedy (4~KiB cap)})
are faster than a single 8~KiB command (\texttt{Greedy}), delivering 20.13 and
14.89~GiB/s, respectively, in Figure~\ref{fig:motivation_merge_bandwidth}(a).
This gap reflects the drop in measured random-read bandwidth from 4~KiB to
8~KiB in Figure~\ref{fig:motivation_ssd_bandwidth}(b), raising the question of
whether capping every command at 4~KiB is sufficient.

Capping every command at 4~KiB is not sufficient because shifting the starting
LBA reverses the bandwidth ranking across partitions. At 0\% alignment, the
segment at the bottom of Figure~\ref{fig:motivation_merge_bandwidth}(b) spans
offsets from 2~KiB up to 10~KiB relative to a 4~KiB boundary. Both 4~KiB
commands in \texttt{Greedy (4~KiB cap)} cross a 4~KiB boundary, and bandwidth drops to
11.51~GiB/s, below both unmerged 2~KiB reads (11.75~GiB/s) and \texttt{Greedy}
(13.25~GiB/s) in Figure~\ref{fig:motivation_merge_bandwidth}(a). Both request
size and starting LBA therefore determine read benefit: SSD random-read
bandwidth does not grow monotonically with request size
(Figure~\ref{fig:motivation_ssd_bandwidth}(b)), and read requests crossing a
4~KiB boundary can trigger extra device-internal reads~\cite{lee2026how}.

\textbf{Command-partition cost.}
Given the same contiguous segment, read benefit depends on both request size
and starting LBA, and the SSD bandwidth profile helps compare the estimated
read times of feasible command partitions.
Applying this insight, \sys selects command partitions using measured device
bandwidth and starting LBA alignment
(Section~\ref{sec:nvme_command_formation}), reaching 15.73~GiB/s under the same
2~KiB-shifted condition (Figure~\ref{fig:motivation_merge_bandwidth}).

Together, these observations show that whether bringing adjacent feature rows
into the same feature gather is worthwhile depends on whether the reader can
serve them with a faster NVMe command partition. Downstream NVMe command
formation and upstream row selection in feature placement and neighbor sampling
must therefore share a common assessment of read cost.

\section{Design and Implementation}
\label{sec:design}

\subsection{Overview}
\label{sec:design_overview}
\begin{figure}[t]
  \centering
  \includegraphics[width=\linewidth]{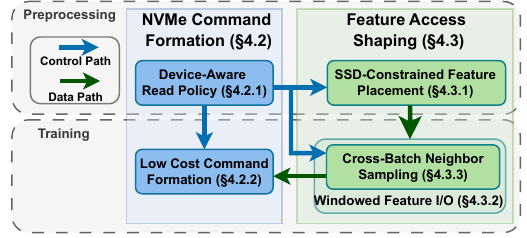}
  \caption{Control and data paths in \sys. The read policy guides command formation, neighbor sampling, and feature placement. During training, the sampler uses the reordered layout, and the reader receives the window's SSD misses.}
  \label{fig:design_overview}
\end{figure}

We design \sys as a system with two components to address the challenges
in \S\ref{sec:greedy_merging_challenges}. Feature Access Shaping
(\S\ref{sec:feature_access_shaping}) brings more physically contiguous
feature rows into the same feature gather.
Given the resulting cache misses, NVMe Command Formation
(\S\ref{sec:nvme_command_formation}) uses estimated read time to choose
how to divide each contiguous segment into NVMe read commands.

Figure~\ref{fig:design_overview} shows the workflow of \sys. Before
training, \emph{SSD-Constrained Feature Placement} lays out feature rows
likely to be requested together at contiguous addresses on the same SSD.
During training, \emph{Windowed Feature I/O} groups consecutive mini-batches
into an accumulator window. \emph{Cross-Batch Neighbor Sampling} then
selects eligible neighbors one hop at a time across the window, favoring
candidates that yield estimated read-time savings when the reader
fetches them together under this layout.
After the final hop, \sys issues one shared feature gather for all
distinct rows needed across the window. A cache lookup identifies the
actual misses and hands them to \emph{Low-Cost Command Formation}, which
builds NVMe read commands for those rows on the GPU. Once the fetched
features arrive, the mini-batches proceed in their original order,
retrieving the inputs for their computation graphs and applying one
parameter update per mini-batch.
Both placement and sampling therefore need to anticipate when the reader
can fetch adjacent rows faster with one command than with several. We
describe the \emph{Device-Aware Read Policy} first because it provides
that estimate.

\subsection{NVMe Command Formation}
\label{sec:nvme_command_formation}

\subsubsection{Device-Aware Read Policy}
\label{sec:device_aware_read_policy}

For an NVMe read command of $s$ bytes, \sys estimates the read time as
$t(s)=s/B(s)$ seconds, where $B(s)$ is the measured random-read bandwidth
in bytes per second at that request size (Figure~\ref{fig:motivation_ssd_bandwidth}(b)).
A command covering $n$ consecutive feature rows of width $w$ bytes reads
$s=nw$ bytes. Its starting offset within a 4~KiB page determines whether
\sys allows that size. For each row count and starting offset, \sys can
therefore compare feasible command partitions before training by summing
the command times in each partition.

Motivated by the bandwidth loss observed for misaligned 4~KiB reads in
\S\ref{sec:challenge_partition}, \sys allows a multi-row command only if
it fits within one page or starts at a page boundary and spans whole
pages. For each multi-row length allowed at a page boundary, the
\emph{best split} is the partition
with the lowest total estimated read time among those that cover exactly
the same rows with two or more commands satisfying these address
constraints. \sys finds this split by dynamic programming over shorter
segments and admits the length if the estimated time for one command is
at most that of the best split. This
comparison also holds at any offset where the segment still fits in one
page, because shifting it preserves the command sizes and hence the
estimated time of every partition. A single row is always admitted.
Given a starting byte offset $o$ within a page and $n$ remaining
consecutive rows, $L(o,n)$ returns the largest admitted row count that
fits at $o$ and does not exceed $n$.

\sys uses the same comparison to rank command lengths by the fraction of
the best split time they save. Ranks start at zero, and an admitted
length that ties its best split has rank zero. If $L(o,n)=k$, feature
placement uses $\mathrm{GR}(k)$ to score pairs of positions that can
share the command (\S\ref{sec:ssd_constrained_placement}), and the
sampler uses it to prioritize candidate neighbors during initial
selection (\S\ref{sec:cross_batch_sampling}).

\subsubsection{Low-Cost Command Formation}
\label{sec:low_cost_command_formation}

Once cache lookup identifies the missing feature rows, the GPU forms
NVMe read commands without repeating the
split comparisons made before training. For each contiguous segment,
it evaluates $L(o,n)$ using a bit mask of admitted lengths. The lowest
bit represents one row, the next bit two rows, and so on. A set bit
marks an admitted length. The GPU keeps only the set bits for lengths
that fit at the current page offset $o$ and cover at most the $n$
remaining rows. The one-row bit always remains set. The highest
remaining set bit gives $L(o,n)$, so choosing a command length takes
only a few bit operations.

To find the contiguous segments, the GPU computes the SSD and
device-local starting LBA of each missing row from feature placement
and row width. It sorts the rows by SSD and LBA, mapping each original
input position to its output row so that each mini-batch can retrieve
its features in its own node order. A change of SSD or an address gap
starts a new segment. The GPU processes segments in parallel. Within
each segment, it takes $L(o,n)$ rows for the next command and advances
to the first unread row until it reaches the segment end. For each
command, the GPU emits a request descriptor with the starting LBA,
length in logical blocks, and destination addresses that the queue
service uses to submit the read~\cite{nvmeNvm12}. We evaluate the GPU
time spent on command formation in Table~\ref{tab:evaluation_command_formation}.

\subsection{Feature Access Shaping}
\label{sec:feature_access_shaping}
\begin{figure*}[t]
  \centering
  \includegraphics[width=\linewidth]{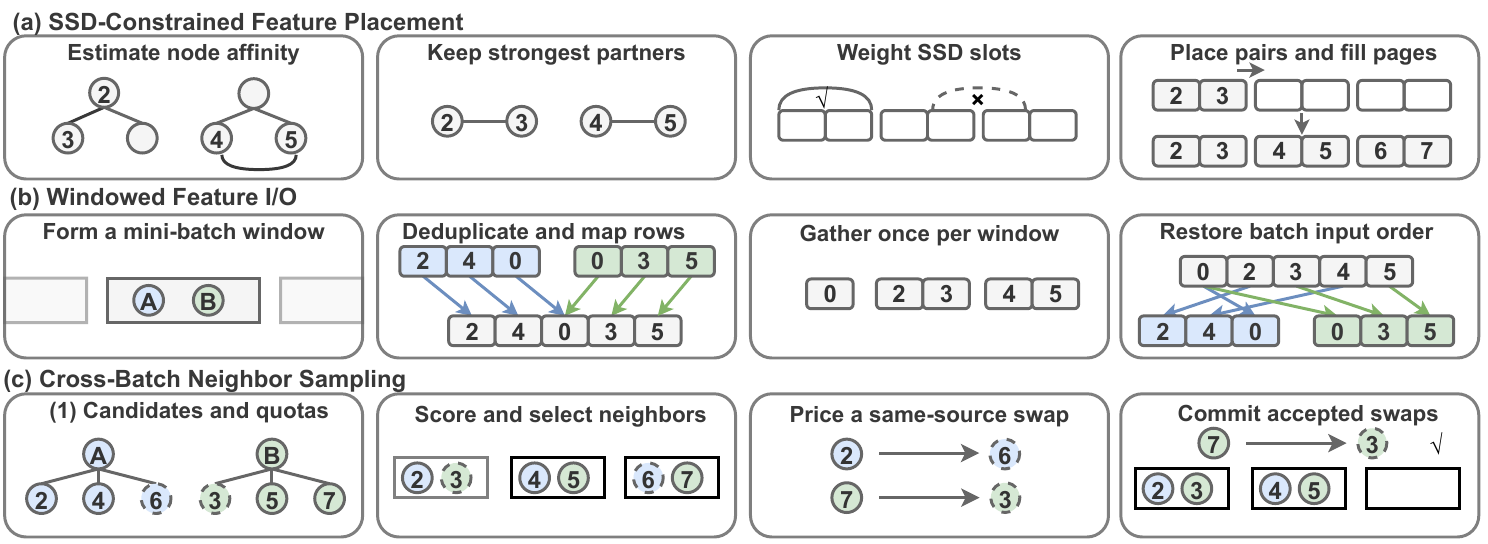}
  \caption{Feature access shaping. (a) SSD-constrained feature placement puts related feature rows on the same page. (b) Windowed feature I/O gathers each distinct row once and restores the input order of each mini-batch. (c) Cross-batch neighbor sampling evaluates swaps within the same source node to favor neighbors whose feature rows can be read together.}
  \label{fig:design_feature_access_shaping}
\end{figure*}

If every missing row in a feature gather is isolated, the reader can
issue only single-row commands. To share a command that saves read time,
the rows must occupy a suitable contiguous interval on one SSD and must
all be requested in the same gather. \emph{Windowed Feature I/O} brings
requests from different mini-batches and hops into one gather so the
reader can merge adjacent rows across those boundaries. Within that
window, \emph{Cross-Batch Neighbor Sampling} favors neighbors whose
rows can share a command with rows needed by other sources. The merge
opportunities available to both depend on the physical layout.
Before training, \emph{SSD-Constrained Feature Placement} places likely
partners at addresses where reading them together would save time
(Figure~\ref{fig:design_feature_access_shaping}(a)).

\subsubsection{SSD-Constrained Feature Placement}
\label{sec:ssd_constrained_placement}

With cache membership fixed, \sys must choose positions for the SSD
rows before it knows which rows each gather will request. Graph topology
reveals two opportunities for joint access in
Figure~\ref{fig:design_feature_access_shaping}(a), where each 4~KiB
page holds two 2~KiB rows. The pair $(2,3)$ is needed when source 2
selects neighbor 3 because the source already belongs to the computation
graph. Nodes 4 and 5 are neighbors of the same source, so $(4,5)$ can
be requested together when that source selects both, even if its own
row is cached.

At each hop, \sys weights the chance of drawing the required neighbor
or neighbors as candidates by how often pre-sampling expanded the
source. The final selection determines whether this opportunity leads
to a request for both rows. For high-degree sources, \sys limits how many pairs of
their neighbors it enumerates. Combining the evidence across sources
and hops gives $A(u,v)\in[0,1]$, an affinity score for joint access to
the rows of distinct SSD nodes $u$ and $v$. Each node retains only its
highest-affinity partners for placement.

The device-aware read policy (\S\ref{sec:device_aware_read_policy})
determines where those partners can share a profitable command. In
Figure~\ref{fig:design_feature_access_shaping}(a), $(2,3)$ and $(4,5)$
each fill one page, so an aligned command can read either pair. Rows
3 and 4 are also adjacent, but their two-row interval crosses a page
boundary and contributes no weight. For distinct row positions
$i$ and $j$ numbered from zero within a stripe on one SSD, $W(i,j)$
is the dimensionless weight for placing partners there. An interval of
$n$ rows covering both positions qualifies only if $L(o,n)=n$ at its
actual starting offset $o$ and $\mathrm{GR}(n)>0$. The weight is zero
if no interval qualifies. Otherwise, \sys divides the highest qualifying
gain rank by the distance in rows because the gather must also request
every intervening row.

By combining node affinity $A(u,v)$ with position weight $W(i,j)$,
\sys chooses both the next row to place and the end of the occupied
interval to extend. A placement segment starts as a contiguous range
of empty row positions within a stripe on one SSD. \sys fills it in the
style of Prim's algorithm, seeding the center with a high-affinity pair
when one is available and the central positions have positive weight. Each placed
node $u$ at position $i$ nominates its unplaced partners. For each
candidate $v$ and open end $j$, \sys sums $A(u,v)$ times $W(i,j)$
over the nodes that nominated $v$. It selects the placement with the
highest positive total. If no score is positive, it takes the
next unplaced row in input order, starting an empty segment at the
center or extending the side with more room.
Nominations can continue across a segment boundary when a profitable
command spans it within the same stripe. The resulting layout fixes
the device and address of each SSD row. The reader can exploit that layout
when one gather requests every row in a profitable interval.

\subsubsection{Windowed Feature I/O}
\label{sec:windowed_feature_io}

Physically adjacent SSD rows still require separate commands if they
arrive in different feature gathers. An accumulator window brings requests
from consecutive mini-batches into one gather so the reader can combine
adjacent misses across batches. In
Figure~\ref{fig:design_feature_access_shaping}(b), mini-batch A requests
$(2,4,0)$ and B requests $(0,3,5)$. Separate gathers fetch cached row 0
twice~\cite{zhang20212pgraph,zhuFastGLGPUEfficientFramework2024}, and
each sees only one row of each adjacent SSD pair. A shared gather fetches
row 0 once and lets the reader issue one command for $(2,3)$ and one
for $(4,5)$.

Before sampling, \sys groups up to $K$ consecutive mini-batches in
training order. After the final hop, it issues one gather for the union
of their required feature rows. Each mini-batch maps its local row indices
through the union to the shared buffer, placing row 0 last in A and first
in B. The trainer uses each mini-batch's own labels and computation graph
for one parameter update in the original order.
At each hop, the sampler selects neighbors for each mini-batch,
determining which additional feature rows it needs. If A already needs
row 2, selecting the neighbor whose feature is in row 3 for B lets the
reader fetch both rows with one command.

\subsubsection{Cross-Batch Neighbor Sampling}
\label{sec:cross_batch_sampling}

A sampler choosing neighbors for one source in isolation can miss a
shared SSD read whose rows come from different mini-batches.
The core insight of \emph{Cross-Batch Neighbor Sampling} lies in using
a window-wide view of the choices still open at each hop to select
neighbors from different mini-batches whose rows can share an SSD read.

In Figure~\ref{fig:design_feature_access_shaping}(c), a source in
mini-batch A chooses two SSD neighbors from $\{2,4,6\}$ and one in B
chooses two from $\{3,5,7\}$. With the layout in
Figure~\ref{fig:design_feature_access_shaping}(a), the initial choices
$\{2,4\}$ and $\{5,7\}$ let $(4,5)$ share a command but leave 2 and 7
to be read separately. Seeing that A needs 2 gives B a reason to choose
3 over 7. With one command for $(2,3)$ and one for $(4,5)$, the swap
reduces three commands to two for the same 8~KiB in this example.
Since fewer commands can take longer (\S\ref{sec:challenge_partition}),
the decision depends on how much read time this swap would save.

The coarse pass uses the window to find rows that \emph{could} share a
command. Each source expansion draws candidates without replacement
from its distinct neighbors. Its random prefix, up to the fanout, fixes
the cached neighbors and the number of SSD neighbors. To fill the SSD
slots, the sampler considers all candidate SSD rows at this hop
alongside the SSD rows already required by seeds and earlier hops. For
each candidate, it looks up the command that would cover its row if the
surrounding contiguous segment were selected. Commands with higher gain
ranks under the SSD bandwidth profile give their candidates priority
(\S\ref{sec:device_aware_read_policy}). Each substitution stays within
the same source and mini-batch, though it can change the features used
in training.

The fine pass tests which commands the sources would \emph{actually}
form together. Each eligible expansion nominates at most one swap.
Several sources may need to supply different rows to complete one
command, so the sampler groups nominations by the SSD region of the
incoming row. It tests the group together, then combinations by contiguous
segment and individual adjustments. For each trial, it applies $L(o,n)$
to the affected segments of selected and previously required rows and
sums $t(s)$ before and after the swaps. If another expansion still needs
7, its read stays in the estimate. Trials first compare the increase in
time saved over reading each distinct row separately, then the reduction
in total estimated read time to break ties. In the figure both choices
require four distinct rows, so both improvements equal about
$0.76\,\mu\mathrm{s}$.

An improving proposal must win every affected SSD region before it can
commit. This lets the GPU commit swaps on disjoint regions in parallel
while preventing conflicting changes to the same segment. Each
mini-batch expands its selected neighbors at the next hop. After the
final hop, \sys dispatches one gather for the union of required rows,
and cache lookup identifies the actual misses
(Figure~\ref{fig:design_feature_access_shaping}(b)).

\subsection{Implementation Details}
\label{sec:design_implementation}

Existing I/O paths and gather kernels limit pipeline overlap among sampling,
feature transfers, and training. GIDS dedicates all gather warps to I/O and
waits for them to finish. Hyperion batches asynchronous submissions, then
uses many threads to process completions together, leaving queue entries
idle. \sys decouples thread count from queue capacity and refills queues as
commands complete, sustaining higher SSD read bandwidth with less than 1\%
of the A100's resident thread capacity.\footnote{We used GPT 6.2 sol, GPT 6.1 sol,
and DeepSeek V4 Flash to assist with parts of the implementation, such as writing
individual functions. We carefully reviewed the resulting code.}

Synchronous gather kernels occupy GPU threads copying CPU cache hits.
\sys packs these rows on the CPU in destination order for asynchronous
transfer alongside GPU cache copies and SSD reads into disjoint regions.
Two slots let sampling and transfers for the next window overlap training
on the current one, substantially reducing trainer wait
(Section~\ref{sec:evaluation_components}). \sys publishes each window once
features and row mappings are ready, and the trainer releases its slot
after the final mini-batch.

\section{Evaluation}
\label{sec:evaluation}

\subsection{Experimental Setup}
\label{sec:evaluation_setup}
\begin{table}[t]
  \centering
  \small
  \setlength{\tabcolsep}{3pt}
  \caption{Statistics of the graph datasets used in the evaluation.}
  \label{tab:graph_dataset_statistics}
  \begin{tabular*}{\linewidth}{@{\extracolsep{\fill}}lrrrrr@{}}
    \toprule[1pt]
    Dataset & PA & UKS & IG & CL & UKL \\
    \midrule
    Vertices Num. & 111M & 132M & 269M & 1B & 0.8B \\
    Edges Num. & 3.3B & 5.5B & 3.7B & 43B & 48B \\
    Topology Size & 14GB & 23GB & 17GB & 178GB & 197GB \\
    Feature Dim. & 128 & 256 & 1,024 & 512 & 2,048 \\
    Feature Size & 57GB & 135GB & 1TB & 2TB & 6.4TB \\
    \bottomrule[1pt]
  \end{tabular*}
\end{table}

\noindent\textbf{Hardware Platform.}
Four 2~TB SSDs can hold the largest feature table (Section~\ref{sec:motivation}), so we compare all systems on the same four Samsung 990 PRO SSDs. All systems use one NVIDIA A100 GPU (80~GiB) on a server with two 12-core Intel Xeon Silver 4310 processors and 512~GiB of host memory.

\noindent\textbf{Baselines.}
GIDS~\cite{parkAcceleratingSamplingAggregation2024} accumulates requests from several mini-batches without deduplicating feature rows across them. For a fair comparison, we add our window-level deduplication to GIDS so that it fetches each distinct row once per accumulator window. We enable its window buffer and use one feature row per SSD page.
Hyperion~\cite{sun2025hyperion} issues one NVMe read command per missing feature row. Its asynchronous I/O path requires enough submission and completion queue entries on each SSD for all reads issued before completion processing begins. Feature gathers can exceed this capacity on our four SSDs. We therefore use a synchronous variant of Hyperion that submits a group of requests sized to fit the queues and immediately runs the completion routine. The next group is submitted once the current group completes.
DiGiT~\cite{10.1145/3828523.3857094} groups seed nodes in breadth-first order and can read two adjacent rows in one command. We use these baseline configurations by default throughout the evaluation.
For end-to-end epoch time, we skip epoch~0 and report the mean wall-clock time of epochs~1 and~2.

\noindent\textbf{GNN Models.}
Unless otherwise specified, we use two layers for each model and a fanout of $[25, 10]$ from the seed nodes outward, following the defaults in the Hyperion trainer. GraphSAGE~\cite{NIPS2017_5dd9db5e} averages neighbor features, GCN~\cite{kipfSemisupervisedClassificationGraph2016} uses degree-normalized aggregation, and GAT~\cite{velivckovic2017graph} uses four attention heads per layer.

\noindent\textbf{Datasets.}
Table~\ref{tab:graph_dataset_statistics} lists the graph sizes and feature dimensions for Papers100M (PA)~\cite{huOpenGraphBenchmark2020}, IGB-full (IG)~\cite{khatuaIGBAddressingGaps2023}, ClueWeb12 (CL)~\cite{lawClueWeb12}, and the UK-2014 subgraph (UKS) and full graph (UKL)~\cite{lawUK2014}.
To limit the running time of the throughput experiments, we select 1\% of the nodes in each graph as training seed nodes. All systems use the same set in mini-batches of 8,000. For accuracy experiments, we use the original features and labels on PA and IG. We use the full official training, validation, and test splits on PA and take every tenth node from each official split on IG.
For the main throughput comparison, we allocate GPU/CPU feature caches of 2/10~GiB for the smaller datasets (PA and UKS), 20/100~GiB for the larger datasets (IG and CL), and 20/200~GiB for UKL, which has the largest feature table. The \sys accumulator window holds 16 mini-batches on PA, four on UKS, IG, and CL, and two on UKL.

\subsection{End-to-End Training Performance}
\label{sec:evaluation_end_to_end}

\subsubsection{Epoch Time}
\label{sec:evaluation_epoch_time}
\begin{figure*}[t]
  \centering
  \includegraphics[width=\linewidth]{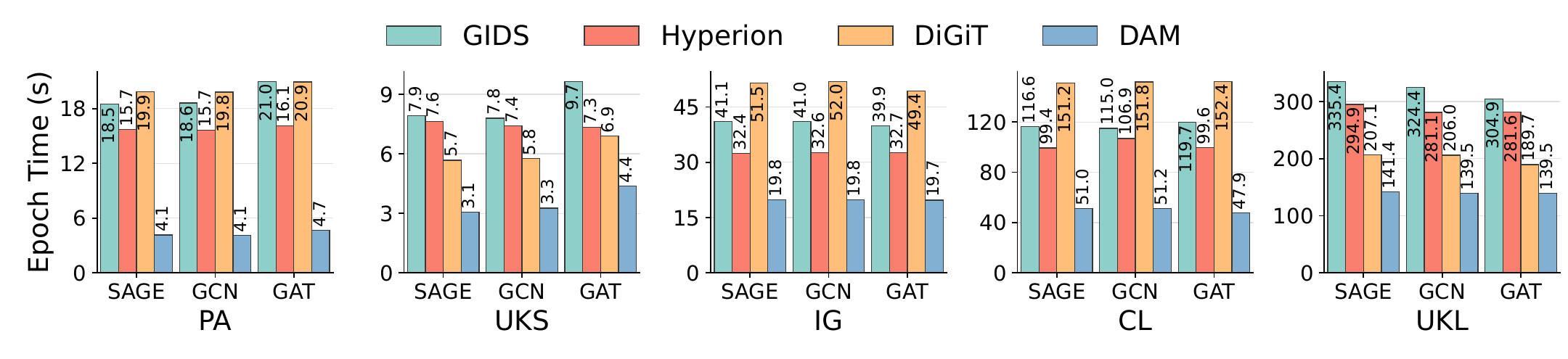}
  \caption{End-to-end epoch time for GIDS, Hyperion, DiGiT, and DAM
    across three graph neural network models and five datasets.}
  \label{fig:evaluation_epoch_time}
\end{figure*}

\sys achieves the shortest epoch time in all 15 configurations in Figure~\ref{fig:evaluation_epoch_time}, reducing epoch time by 26.5\% to 73.8\% relative to the fastest baseline for each model and dataset.
Device-aware reads and a pipeline that overlaps feature delivery with model computation translate higher SSD read bandwidth into faster end-to-end training. Section~\ref{sec:evaluation_feature_io} examines feature traffic, bandwidth, and the overlap between feature delivery and training.

\subsubsection{Feature Delivery and Trainer Wait}
\label{sec:evaluation_feature_io}
\begin{table*}[t]
  \centering
  \caption{Mean per-epoch feature I/O volume (GiB), time (s), and aggregate bandwidth (GiB/s) during GCN training.}
  \label{tab:evaluation_io_volume}
  \scriptsize
  \setlength{\tabcolsep}{0.85pt}
  \begin{tabular*}{\linewidth}{@{\extracolsep{\fill}}l*{24}{r}@{}}
    \toprule[1pt]
    & \multicolumn{6}{c}{GIDS} & \multicolumn{6}{c}{Hyperion}
    & \multicolumn{6}{c}{DiGiT} & \multicolumn{6}{c}{DAM} \\
    \cmidrule(lr){2-7}\cmidrule(lr){8-13}\cmidrule(lr){14-19}\cmidrule(lr){20-25}
    Dataset & CPU & GPU & SSD & Total & Time & BW & CPU & GPU & SSD & Total & Time & BW
    & CPU & GPU & SSD & Total & Time & BW & CPU & GPU & SSD & Total & Time & BW \\
    \midrule
    PA  & 28.1 & 0.1 & 24.4 & 52.6 & 16.0 & 3.3 & 24.7 & 15.5 & 23.3 & 63.4 & 13.9 & 4.6
        & 35.2 & 2.2 & 24.7 & 62.1 & 16.4 & 3.8 & 21.2 & 9.4 & 20.2 & 50.8 & 4.1 & 12.5 \\
    UKS & 28.3 & 0.9 & 16.6 & 45.8 & 4.7 & 9.7 & 19.7 & 45.8 & 15.6 & 81.2 & 6.1 & 13.4
        & 23.7 & 0.6 & 13.4 & 37.8 & 4.4 & 8.5 & 19.0 & 29.4 & 14.7 & 63.1 & 2.3 & 28.0 \\
    IG  & 361.0 & 21.6 & 205.9 & 588.4 & 25.4 & 23.1 & 243.4 & 156.7 & 198.8 & 599.0 & 29.3 & 20.4
        & 354.1 & 20.1 & 214.7 & 588.9 & 28.1 & 21.0 & 240.2 & 145.8 & 179.4 & 565.4 & 19.6 & 28.8 \\
    CL  & 626.6 & 19.7 & 443.2 & 1089.5 & 65.3 & 16.7 & 370.8 & 466.9 & 400.2 & 1237.9 & 81.0 & 15.3
        & 470.0 & 10.1 & 390.4 & 870.5 & 58.7 & 14.8 & 368.5 & 401.3 & 353.5 & 1123.3 & 38.9 & 28.9 \\
    UKL & 2693.6 & 44.2 & 1524.3 & 4262.2 & 187.0 & 22.8 & 1669.3 & 1496.3 & 1377.6 & 4543.3 & 265.1 & 17.1
        & 1132.4 & 8.5 & 1130.7 & 2271.6 & 113.4 & 20.0 & 1644.1 & 1389.4 & 1217.0 & 4250.5 & 139.1 & 30.5 \\
    \bottomrule[1pt]
  \end{tabular*}
\end{table*}

Table~\ref{tab:evaluation_io_volume} shows that across the five GCN workloads, \sys transfers about 6\%--22\% fewer feature bytes per epoch than Hyperion and achieves 1.4 to 2.7 times its total feature I/O bandwidth. On PA, traffic from the CPU cache, GPU cache, and SSDs falls from 63.4 to 50.8~GiB per epoch, while bandwidth rises from 4.6 to 12.5~GiB/s. When several mini-batches in a window need the same feature row, \sys fetches it once for all of them.

On UKL, DiGiT reads fewer bytes from SSD and transfers fewer feature bytes overall than \sys. Yet \sys achieves higher total feature I/O bandwidth (30.5 versus 20.0~GiB/s) and finishes each GCN epoch sooner (Figure~\ref{fig:evaluation_epoch_time}).
The two systems schedule feature delivery differently. DiGiT samples the next mini-batch and submits its feature read before starting model computation on the current batch. In \sys, the sampling service can both sample neighbors and fetch features for the next window while the trainer processes the current window (Section~\ref{sec:design_implementation}). With this overlap, feature delivery delays the trainer only when the next window is still being prepared at the point of use.

\subsubsection{Test Accuracy}
\label{sec:evaluation_accuracy}
\label{sec:evaluation_test_accuracy}
\begin{table}[t]
  \centering
  \caption{Test accuracy (\%) on Papers100M (PA) and IGB-full (IG) at the
    checkpoint with the highest validation accuracy for each system and model.}
  \label{tab:final_accuracy}
  \small
  \setlength{\tabcolsep}{3pt}
  \begin{tabular*}{\linewidth}{@{\extracolsep{\fill}}l*{6}{c}@{}}
    \toprule[1pt]
    & \multicolumn{2}{c}{GAT} & \multicolumn{2}{c}{GCN}
    & \multicolumn{2}{c}{GraphSAGE} \\
    \cmidrule[0.4pt](lr){2-3}\cmidrule[0.4pt](lr){4-5}\cmidrule[0.4pt](lr){6-7}
    Framework & PA & IG & PA & IG & PA & IG \\
    \midrule
    Hyperion & 60.73 & 56.62 & 62.26 & 57.42 & 62.75 & 59.68 \\
    DiGiT    & 58.95 & 56.38 & 61.57 & 57.59 & 61.77 & 59.55 \\
    DAM      & 60.91 & 56.57 & 62.61 & 57.50
             & 62.70 & 59.92 \\
    \bottomrule[1pt]
  \end{tabular*}
\end{table}

The per-source sampling budget in \sys preserves the fanout and the cached neighbors in each random sample, allowing substitutions only among SSD neighbors of the same source (Section~\ref{sec:cross_batch_sampling}). With this constraint, \sys achieves test accuracy comparable to that of Hyperion, with differences ranging from $-0.05$ to $+0.35$ percentage points across the six comparisons in Table~\ref{tab:final_accuracy}.
On PA, DiGiT falls below Hyperion on all three models. Its breadth-first schedule shuffles blocks of seed nodes, keeping nearby nodes together across epochs~\cite{10.1145/3828523.3857094}. This limits how freely seed nodes mix within mini-batches and may contribute to the larger accuracy gap.

\subsection{Component Ablation}
\label{sec:evaluation_ablation}

\subsubsection{End-to-End ablation}
\label{sec:evaluation_components}
\begin{figure}[t]
  \centering
  \includegraphics[width=\linewidth]{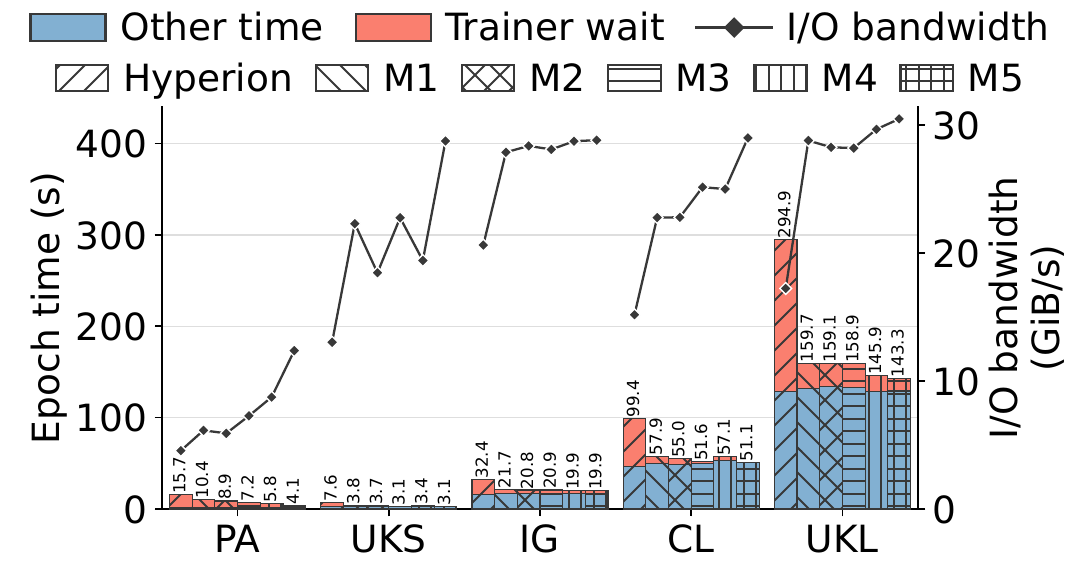}
  \caption{End-to-end ablation of DAM on five datasets with Hyperion as the
    baseline, measuring GraphSAGE epoch time and total feature I/O bandwidth.}
  \label{fig:evaluation_e2e_ablation}
\end{figure}

With merging disabled, the two-slot \sys pipeline trains GraphSAGE $1.48$--$2.05\times$ as fast as Hyperion and $1.36$--$2.66\times$ as fast as the same \sys reader with serial transfers and one slot. M1 through M5 in Figure~\ref{fig:evaluation_e2e_ablation} use the same \sys pipeline and device-aware read policy. M1 merges reads within each mini-batch on a random layout. M2 widens only the gather to an accumulator window. Relative to M2, M3 changes only feature placement, M4 adds only window-wise sampling, and M5 combines both.

Placement alone barely changes epoch time on UKL, and sampling alone lengthens it on CL. In M5, placement puts related rows next to each other on an SSD, and window-wise sampling can select them together for a single read. The pipeline serves these reads alongside CPU cache hits while the trainer processes the preceding window. On PA, combining placement and sampling (M2 to M5) raises total feature I/O bandwidth from 5.91 to 12.37~GiB/s and cuts epoch time from 8.87 to 4.15~s.

\subsubsection{Multi-Row Reads and SSD Bandwidth}
\label{sec:evaluation_ssd_ablation}
\begin{figure}[t]
  \centering
  \includegraphics[width=\linewidth]{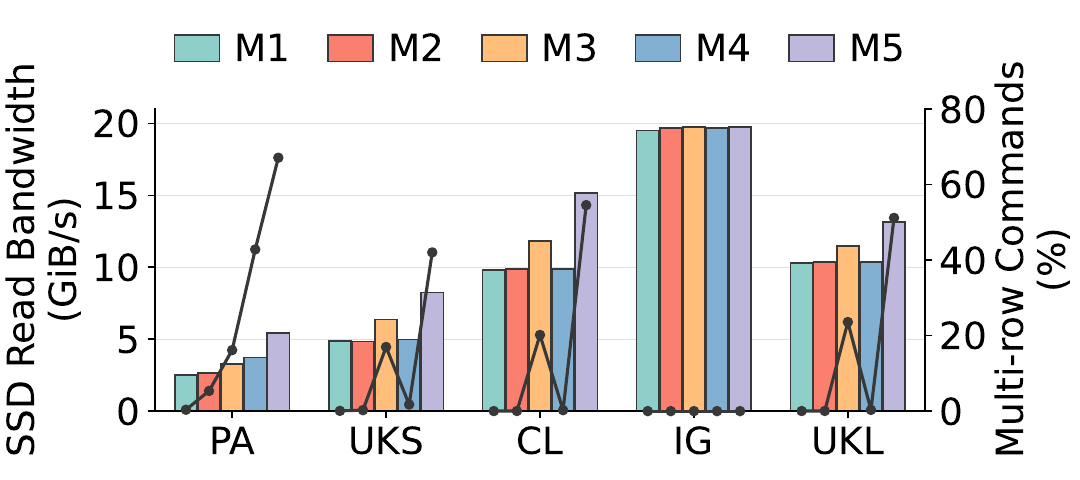}
  \caption{SSD read bandwidth ablation for GraphSAGE training. Bars show
    SSD read bandwidth, and lines show the percentage of completed NVMe
    read commands that fetch multiple feature rows.}
  \label{fig:evaluation_ssd_bandwidth_ablation}
\end{figure}

Figure~\ref{fig:evaluation_ssd_bandwidth_ablation} reports SSD read bandwidth and the share of completed commands that fetch multiple rows, with serial transfers and one IPC slot throughout. A merge requires adjacent rows on the same SSD to be requested in the same feature gather. On CL, only 0.26\% of commands fetch multiple rows with window-wise sampling alone (M4), and 20.2\% do so with optimized placement alone (M3). Combining placement and sampling (M5) raises that share to 54.6\% and increases bandwidth from 9.88~GiB/s in M2 to 15.14~GiB/s. The largest gain is on PA, where M5 delivers $2.05\times$ the SSD read bandwidth of M2 and $2.53\times$ that of Hyperion, the highest-bandwidth external baseline on PA.

On IGB-full (IG), one feature row already occupies 4~KiB, the request size at which the measured SSD bandwidth profile peaks (Figure~\ref{fig:motivation_ssd_bandwidth}(b)). Merging adjacent rows would move reads past this peak, so the device-aware read policy permits only single-row commands. All five IG configurations sustain 19.52--19.77~GiB/s, the highest bandwidths in the ablation and close to the 19.99~GiB/s peak projected from the single-SSD profile for four drives.

\subsubsection{Shared Device-Aware Read Policy}
\label{sec:evaluation_device_guidance}
\begin{table}[t]
  \centering
  \caption{SSD read bandwidth and share of read bytes covered by multi-row
    NVMe read commands for the Greedy and Measured policies. Bold marks the
    highest displayed value per pair, including ties.}
  \label{tab:evaluation_device_guidance}
  \small
  \setlength{\tabcolsep}{2pt}
  \begin{tabular*}{\linewidth}{@{\extracolsep{\fill}}ll*{5}{r}@{}}
    \toprule[1pt]
    Metric & Policy & PA & UKS & CL & IG & UKL \\
    \midrule
    Bandwidth (GiB/s) & Greedy   & 4.63 & 8.78 & 9.81 & 13.81 & \textbf{13.17} \\
                      & Measured & \textbf{5.50} & \textbf{10.04} & \textbf{15.10} & \textbf{19.22} & \textbf{13.17} \\
    \midrule
    Multi-row bytes (\%) & Greedy   & 75.36 & \textbf{69.30} & \textbf{76.18} & \textbf{52.81} & \textbf{67.71} \\
                         & Measured & \textbf{84.81} & 66.12 & 70.60 & 0.00 & \textbf{67.71} \\
    \bottomrule[1pt]
  \end{tabular*}
\end{table}

Table~\ref{tab:evaluation_device_guidance} compares Greedy and Measured, each applied consistently to feature placement, window-wise sampling, and NVMe command formation. On IG, Greedy favors longer commands and fetches 52.8\% of the bytes in multi-row reads. Each row is already 4~KiB, the request size at which the SSD bandwidth profile peaks (Figure~\ref{fig:motivation_ssd_bandwidth}(b)), so merging rows moves those bytes to slower request sizes. Measured follows the profile and reads each row separately, achieving 19.22~GiB/s compared with 13.81~GiB/s for Greedy.
On UKL, both policies reach 13.17~GiB/s because both favor pairing adjacent 8~KiB rows, the only merge that fits the 16~KiB command limit.

\subsection{Overheads, Sensitivity, and Scalability}
\label{sec:evaluation_costs}

\subsubsection{Training and Preprocessing Overheads}
\label{sec:evaluation_command_formation}
\label{sec:evaluation_preprocessing}
\label{sec:evaluation_sampling_cost}
\label{sec:evaluation_window_size}
\label{sec:evaluation_window_memory}
\label{sec:evaluation_sensitivity}
\begin{table}[t]
  \centering
  \caption{Cumulative GPU time for NVMe command formation (ms per epoch).}
  \label{tab:evaluation_command_formation}
  \scriptsize
  \setlength{\tabcolsep}{2pt}
  \begin{tabular*}{\linewidth}{@{\extracolsep{\fill}}lrrrrr@{}}
    \toprule[1pt]
    System & PA & UKS & IG & CL & UKL \\
    \midrule
    Hyperion & 187.9 & 183.1 & 405.6 & 1,472.2 & 1,865.9 \\
    \sys (M5) & 115.6 & 66.7 & 273.4 & 868.1 & 1,034.1 \\
    \bottomrule[1pt]
  \end{tabular*}
\end{table}

\begin{table}[t]
  \centering
  \caption{Feature reordering time and peak resident memory.}
  \label{tab:evaluation_placement_cost}
  \small
  \setlength{\tabcolsep}{3pt}
  \begin{tabular*}{\linewidth}{@{\extracolsep{\fill}}l*{5}{r}@{}}
    \toprule[1pt]
    & PA & UKS & IG & CL & UKL \\
    \midrule
    Pre-sampling (min) & 0.39 & 1.21 & 0.56 & 7.54 & 8.13 \\
    Compute order (min) & 1.03 & 0.64 & 0.40 & 5.36 & 6.18 \\
    Total time (min)   & 2.47 & 3.53 & 3.38 & 27.71 & 52.77 \\
    \midrule
    Peak RSS (GiB) & 19.12 & 26.84 & 26.59 & 203.65 & 213.74 \\
    \bottomrule[1pt]
  \end{tabular*}
\end{table}

With the read policy precomputed, the cumulative GPU time that \sys spends forming NVMe commands is less than 3\% of GraphSAGE epoch time on every dataset (Table~\ref{tab:evaluation_command_formation}, Figure~\ref{fig:evaluation_epoch_time}). The largest offline cost is on UKL, where pre-sampling and feature reordering take 52.77 minutes (Table~\ref{tab:evaluation_placement_cost}). The GraphSAGE, GCN, and GAT runs on UKL all reuse that layout, spreading the one-time cost across models and epochs.

\begin{table}[t]
  \centering
  \caption{Cumulative GPU sampling time per epoch (s).}
  \label{tab:evaluation_sampling_epoch_time}
  \scriptsize
  \setlength{\tabcolsep}{2pt}
  \begin{tabular*}{\linewidth}{@{\extracolsep{\fill}}lrrrrr@{}}
    \toprule[1pt]
    Sampler & PA & UKS & IG & CL & UKL \\
    \midrule
    Uniform & 0.339 & 0.249 & 0.490 & 7.678 & 9.961 \\
    Window-wise & 0.708 & 0.610 & 1.109 & 14.678 & 13.837 \\
    \bottomrule[1pt]
  \end{tabular*}
\end{table}

\begin{figure}[t]
  \centering
  \includegraphics[width=\linewidth]{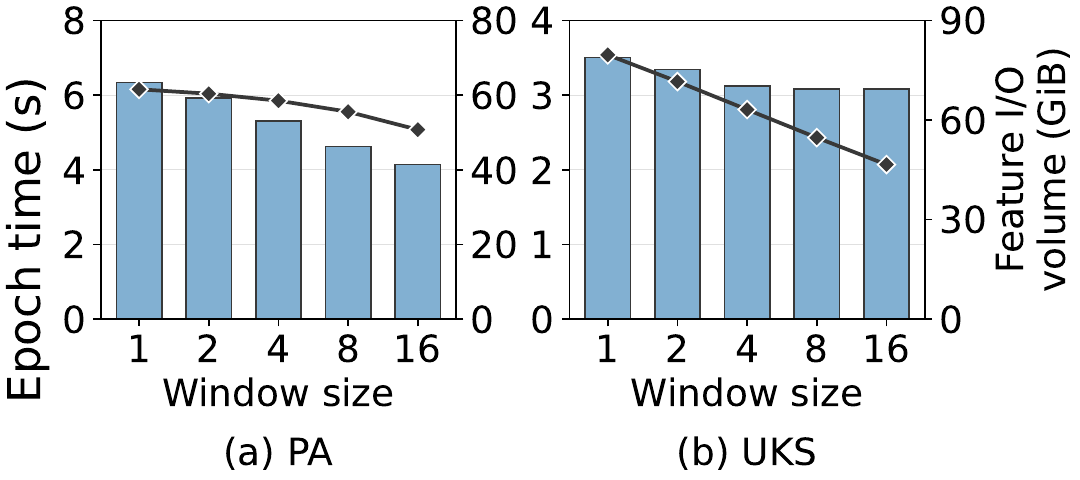}
  \caption{Mean epoch time (bars) and total feature I/O volume per epoch (lines) by window size on (a) Papers100M and (b) the UK-2014 subgraph.}
  \label{fig:evaluation_window_budget}
\end{figure}

\begin{table}[t]
  \centering
  \caption{GPU memory allocated to the service memory pool and IPC feature gather buffers for GraphSAGE (GiB).}
  \label{tab:evaluation_window_memory}
  \setlength{\tabcolsep}{3pt}
  \begin{tabular*}{\linewidth}{@{\extracolsep{\fill}}lrrr@{}}
    \toprule[1pt]
    Dataset & End-to-end \(K\) & At \(K=1\) & At end-to-end \(K\) \\
    \midrule
    PA  & 16 &  2.22 & 17.53 \\
    UKS &  4 &  2.44 &  5.45 \\
    IG  &  4 &  7.72 & 20.24 \\
    CL  &  4 &  7.53 & 14.53 \\
    UKL &  2 & 19.59 & 29.89 \\
    \bottomrule[1pt]
  \end{tabular*}
\end{table}

The pipeline can overlap the extra GPU work of window-wise sampling (Table~\ref{tab:evaluation_sampling_epoch_time}) with training on the preceding window. On the optimized CL layout, enabling window-wise sampling in M5 shortens the epoch to 51.11~s from 51.62~s with uniform sampling in M3 (Figure~\ref{fig:evaluation_e2e_ablation}). Larger windows trade GPU memory for fewer repeated transfers. On PA, increasing the window from one to 16 mini-batches raises the service pool and IPC buffer allocation from 2.22 to 17.53~GiB and shortens the epoch from 6.34 to 4.15~s (Table~\ref{tab:evaluation_window_memory}, Figure~\ref{fig:evaluation_window_budget}).

\subsubsection{CPU Feature Cache Size}
\label{sec:evaluation_cpu_cache}
\begin{figure}[t]
  \centering
  \includegraphics[width=\linewidth]{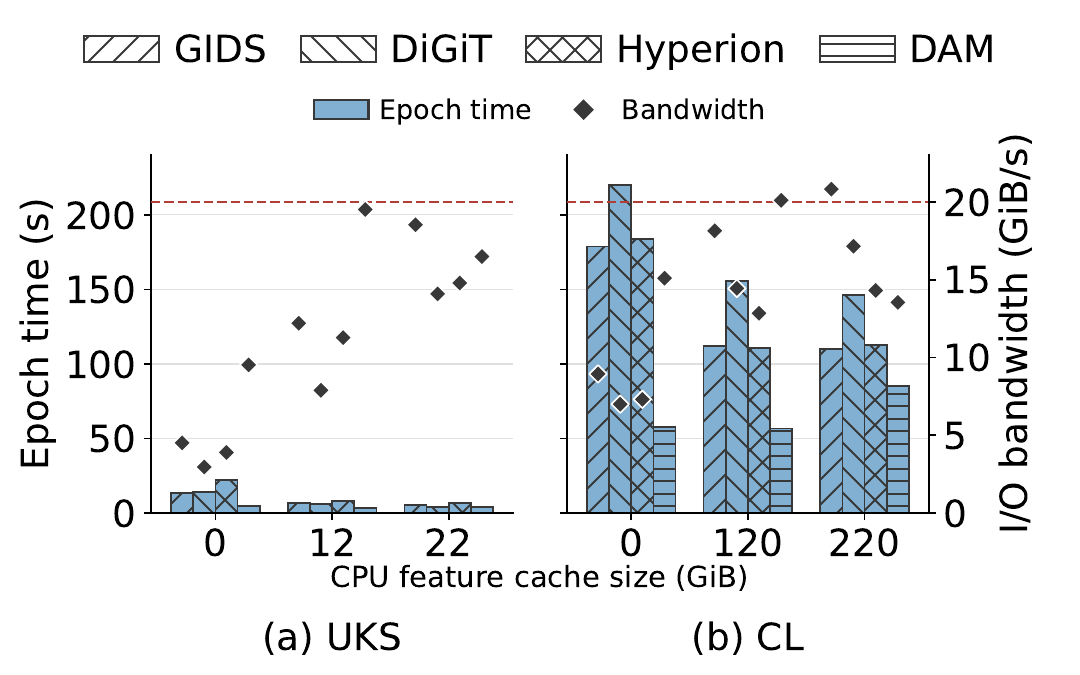}
  \caption{Effect of CPU feature cache size on epoch time and total feature
    I/O bandwidth. Bars show epoch time, and diamonds show bandwidth.}
  \label{fig:evaluation_cache_size}
\end{figure}

With the GPU feature cache disabled, \sys has the shortest GraphSAGE epoch at every CPU feature cache size tested on UKS and CL (Figure~\ref{fig:evaluation_cache_size}). On CL, its speedup over GIDS, the fastest baseline at both extremes, is $3.09\times$ with no CPU feature cache and $1.29\times$ with 220~GiB.

\subsubsection{Sampling Depth}
\label{sec:evaluation_scalability}
\label{sec:evaluation_depth}
\begin{figure}[t]
  \centering
  \includegraphics[width=\linewidth]{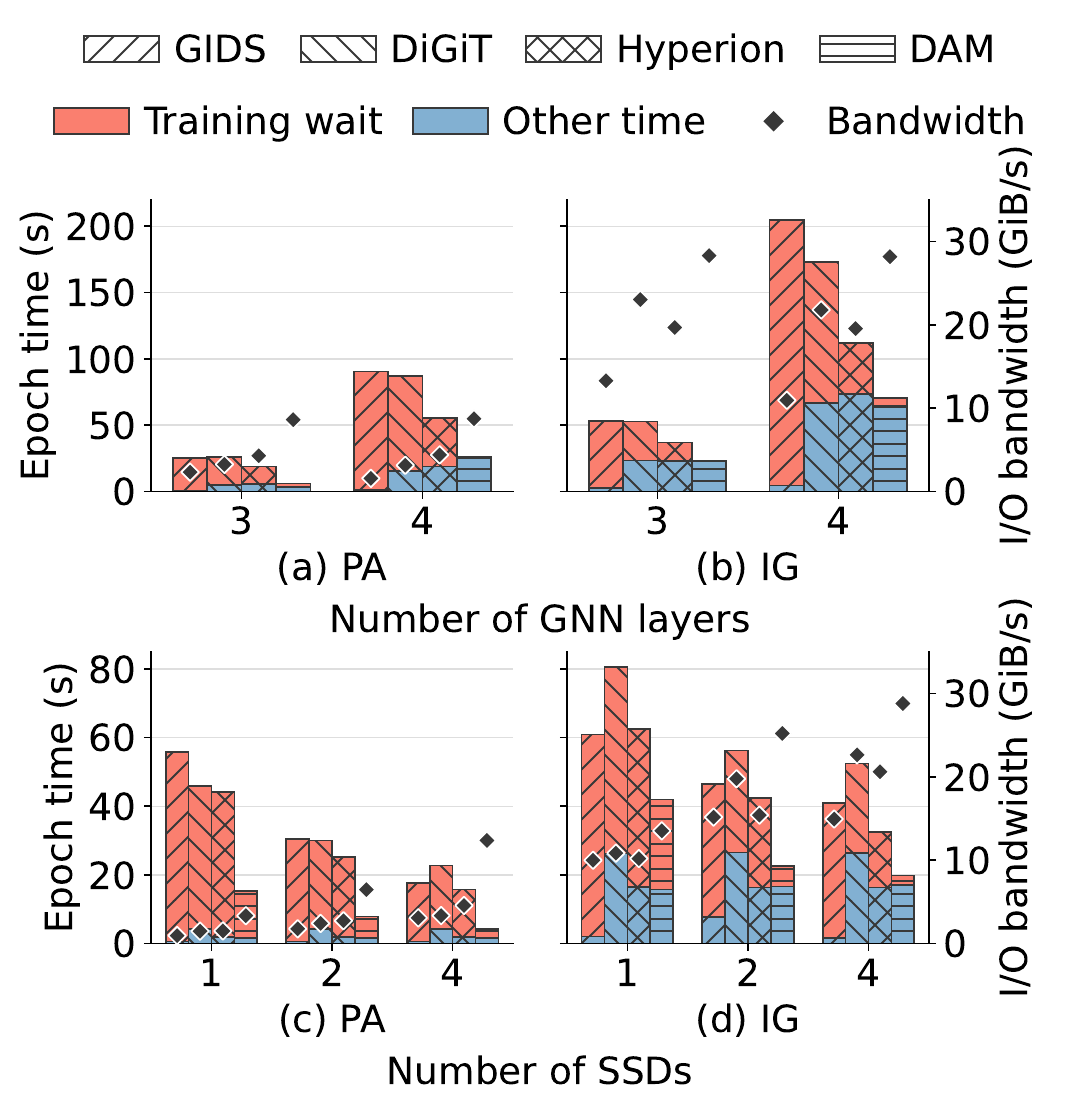}
  \caption{GraphSAGE scalability on PA and IG. Panels (a) and (b) vary depth
    with fanouts \([10, 5, 3]\) and \([10, 5, 3, 3]\). Panels (c) and (d) vary the
    SSD count.}
  \label{fig:evaluation_scalability}
\end{figure}

\sys has the shortest epoch for both three- and four-layer GraphSAGE on PA and IG (Figure~\ref{fig:evaluation_scalability}(a,b)). At four layers, its speedup over Hyperion, the fastest baseline, is $2.12\times$ on PA and $1.59\times$ on IG.

\subsubsection{Training Performance with Fewer SSDs}
\label{sec:evaluation_ssd_count}

\sys has the shortest GraphSAGE epoch on both PA and IG at each tested drive count (one, two, and four SSDs) with fixed cache budgets (Figure~\ref{fig:evaluation_scalability}(c,d)). It also outperforms the fastest four-SSD baseline, Hyperion, using one SSD on PA (15.26 versus 15.72~s per epoch) and two on IG (22.61 versus 32.40~s).

\section{Related Work}
\label{sec:related}

\paragraph{SSD-backed GNN training.}
DiGiT~\cite{10.1145/3828523.3857094}, developed concurrently with \sys,
starts with feature placement. It groups neighboring features according to
SSD page size and row width, then uses each group as a sampling unit.
GINEX~\cite{parkGinexSSDenabledBillionscale2022}
uses lookahead for caching, GIDS~\cite{parkAcceleratingSamplingAggregation2024}
also uses it to maintain I/O concurrency, and Hyperion~\cite{sun2025hyperion}
overlaps GPU-initiated reads with training. \sys extends Hyperion with a
read policy that estimates the benefit of merging rows from the measured
SSD bandwidth at each request size. By co-optimizing feature access shaping
and NVMe command formation under this policy, we achieve higher read
bandwidth on the same SSDs and reduce training stalls.

\paragraph{Graph reordering and feature placement.}
To improve cache locality, FrontOrder~\cite{frontorder2025} reorders
co-active vertices. DiskGNN~\cite{liuDiskGNNBridgingEfficiency2024} packs
features on disk for batches sampled offline. The DiGiT
baseline we evaluate~\cite{10.1145/3828523.3857094} stores neighbors in
pairs. Placing a shared neighbor in another group requires another copy
of its feature row. The default
replication budget permits up to 20\% extra feature storage. \sys reorders
a single copy of each SSD row using predicted joint accesses and the
estimated benefit of each position. The same row can then share a read
with different adjacent rows in different windows.

\paragraph{Neighbor sampling and feature access.}
LABOR~\cite{balin2023labor} favors shared neighbors to reduce feature
traffic. DiGiT~\cite{10.1145/3828523.3857094} reorders seeds for cache
reuse across mini-batches and samples whole groups at the outermost hop.
\sys keeps the mini-batch order and preserves each source's fanout and
initially selected cached neighbors. At every hop it considers SSD
neighbors of the same source individually, scoring exchanges across all
mini-batches in the accumulator window. It weighs the estimated savings
from new merges against those lost by breaking existing merges. This can
improve bandwidth at a fixed feature volume, complementing LABOR.

\paragraph{Coalescing adjacent reads.}
Linux merges requests to adjacent sectors in its multi-queue block
layer~\cite{linux-blk-mq}. FlashGraph~\cite{zheng2015flashgraph} merges
edge-list reads on the same or adjacent pages. In our DiGiT
baseline~\cite{10.1145/3828523.3857094}, a command covers at most two
missing rows from the same predefined group. \sys forms commands after
cache lookup from contiguous missing rows in the window, including rows
from different sources or mini-batches on the same SSD. The starting LBA
and SSD bandwidth profile let the reader combine more than two rows when
a longer command saves time, or split the same interval when shorter
commands deliver higher bandwidth.

\section{Conclusion}
\label{sec:conclusion}

We present \sys, an OOC GNN system that co-optimizes NVMe command formation
and feature access shaping using a measured SSD bandwidth profile.
It reduces training stalls caused by small, scattered SSD reads during feature gathers.
The GPU reader uses estimated read times and starting LBAs to partition
contiguous misses into NVMe read commands.
The same estimates guide which feature rows to store adjacently and which
neighbors to sample together within a window.
Across five datasets and three GNN models on one GPU and four SSDs, \sys
reduces epoch time by 26.5\% to 73.8\% relative to the fastest baseline for
each workload.

\end{document}